\documentclass[
  aps,
  prb,
  reprint,
  groupedaddress,
  amsmath,
  amssymb,
  showkeys
]{revtex4-2}

\usepackage{booktabs}
\usepackage{graphicx}
\graphicspath{{figures/}}
\usepackage{placeins}
\usepackage{xcolor}
\usepackage[
  colorlinks=true,
  linkcolor=black,
  citecolor=black,
  urlcolor=blue
]{hyperref}

\newcommand{\ee}{\varepsilon}

\begin{document}

\title{Electron localization on open and capped conical frusta
in an axial magnetic field}

\author{S. Habib Mazharimousavi}
\email{habib.mazhari@emu.edu.tr}

\author{Selda Kalyoncu Demir}
\email{22600273@emu.edu.tr}

\affiliation{Department of Physics, Faculty of Arts and Sciences,
Eastern Mediterranean University, Famagusta, North Cyprus via Mersin 10,
T\"urkiye}

\date{\today}

\begin{abstract}
How does the shape of a hollow cone influence where an electron is most
likely to be found? We study an electron moving on a cone with its tip
removed, first with two open rims and then with both ends closed by
spherical caps. We compare two descriptions of its motion. One
determines the motion from distances measured along the surface. The
other also accounts for the attraction that arises when a thin material
layer confines the electron to a curved surface. In the first
description, the electron spreads uniformly over the closed surface in
its lowest energy state. In the second, it concentrates near the narrow
end as that end approaches a sharp tip. A magnetic field along the cone
axis can reinforce or reverse this tendency. Over the same range of
fields, the electron concentrates more strongly near the narrow end of a
sharply tapered cone, while on a more gently tapered cone it changes its
angular motion and shifts toward the wider region. The thickness of the
layer limits how far these predictions can be extended toward a perfectly
sharp tip.
\end{abstract}


\maketitle
\section{Introduction}
A right circular cone cut by two planes perpendicular to its axis leaves a
curved wall between two circular rims. We ask how the shape of this wall,
the conditions at its rims, and a magnetic field along its axis determine
the lowest electron energies and the distribution of probability. Two
descriptions of confinement give different answers even on the same surface.

The quantization of a particle whose motion is restricted to a curved
submanifold is subtle because imposing the constraint before quantization need
not give the same theory as confining the particle in the ambient space and
then taking a zero-thickness limit.  Intrinsic quantization leads naturally to
the Laplace-Beltrami Hamiltonian, although the general canonical procedure is
subject to operator-ordering ambiguities \cite{DeWitt1952}.  By contrast, the
confining-potential construction of Jensen and Koppe and its systematic
development by da Costa produce, for a surface embedded in Euclidean three
space, the additional scalar potential
$V_g=-\hbar^2(H_M^2-K)/(2m_e)$
\cite{JensenKoppe1971,daCosta1981,daCosta1982}. Here $V_g$ is the geometric
potential, $H_M$ and $K$ are the mean and Gaussian curvatures, $m_e$ is the
electron mass, and $\hbar$ is the reduced Planck constant.  The distinction between
intrinsic and extrinsic information in the effective Hamiltonian has been
clarified in more general embedded-manifold treatments
\cite{SchusterJaffe2003}.  Electromagnetic fields can be incorporated without
spoiling the normal-tangential separation in an appropriate gauge
\cite{FerrariCuoghi2008}, while more general confinement prescriptions can be
used to engineer geometric terms beyond the standard da Costa potential
\cite{daSilva2017}.

These questions are relevant to low-dimensional structures whose curvature is
comparable with the electronic length scale.  Reviews of curved electron
systems emphasize that bending can alter localization, spectral gaps, and
transport even in the absence of an externally applied potential
\cite{Magarill2005} (see also the recent review \cite{Gentile2022}).  Curvature-induced bound states were established for
quantum waveguides \cite{ExnerSeba1989}, and a geometric potential was
observed in a photonic analogue \cite{Szameit2010}.  Riemannian geometric
effects on electronic states have also been reported in corrugated
nanostructures \cite{Onoe2012}.  The same framework has been applied to
coherent transport through bent surfaces and rolled-up nanotubes
\cite{Marchi2005,Ortix2010}, and to curved two-dimensional electron gases with
anisotropic effective mass \cite{Souza2018}. Conical and rolled-up
geometries are realized, for example, in carbon nanocones
\cite{Krishnan1997} and in strain-driven rolled-up semiconductor nanotubes
\cite{SchmidtEberl2001}, and curvature-induced energy shifts in model
nanostructures have been analyzed in Ref. \cite{EncinosaEtemadi1998}.  These systems are physically
distinct, but together they show that the embedding geometry can become a
controllable part of the effective quantum dynamics.

The cone is a particularly transparent test geometry.  Its lateral surface is
developable and hence has $K=0$ away from the apex, but its nonzero mean
curvature generates an attractive term proportional to the inverse square of the distance from the axis in the thin-layer theory.
At the true apex, the concentrated Gaussian curvature and the inverse-square
interaction make the choice of operator domain physically important.
Self-adjoint extensions and apex regularization for quantum motion on conical
surfaces were studied by Filgueiras and Moraes \cite{FilgueirasMoraes2008}.
Subsequent work compared conical dynamics with and without a constraining
potential \cite{FilgueirasSilvaAndrade2012} and included Aharonov-Bohm flux
and curvature-dependent boundary conditions \cite{SilvaEtAl2015}.

The most directly related analysis is that of Du \emph{et al.}, who derived
the thin-layer eigenvalue problem for a hard-wall truncated cone, calculated
bound-state densities and curvature-induced energy shifts, and studied
coherent transport through a conical junction \cite{DuEtAl2016}.  Wang
\emph{et al.} later used the truncated cone to illustrate geometric
contributions to momentum, orbital angular momentum, and spin-orbit
couplings \cite{WangJiangZong2017}.  More recently, Ye \emph{et al.} showed
that the same inverse-square geometry can generate collapse-like scattering
states and characteristic local-density-of-states oscillations
\cite{YeEtAl2022}.  Thus neither the thin-layer spectrum of an open frustum nor
the appearance of singular conical localization is new by itself.  What is
still useful, and is essential for interpreting the singular limit, is a
side-by-side treatment of the intrinsic and thin-layer Hamiltonians with the
same geometry, boundary conditions, normalization, and limiting procedure.
The principal new results of this work are the spectrum of the capped surface and its magnetic response, treated in
Secs. \ref{sec:capped} and \ref{sec:magnetic}. The open-frustum analysis in Sec. \ref{sec:open}
serves as background and validation. Relative to Ref. \cite{DuEtAl2016} it
adds the closed-form zero-energy threshold, the small-rim asymptotics with
its numerical constant, the logarithmic rate at which the intrinsic
axisymmetric correction vanishes, and an estimate of where the thin-layer description
remains valid.

The inverse-square interaction deserves separate care.  Its spectral behavior
depends on the coupling and on the domain of the Hamiltonian. Above the
critical attractive strength it exhibits fall to the center and loses a lower
energy bound \cite{Case1950,CamblongEtAl2000,EssinGriffiths2006}.  At an ideal
conical apex, different self-adjoint extensions encode additional
short-distance physics \cite{KayStuder1991,BonneauEtAl2001}.  A finite
frustum avoids this ambiguity because its inner rim supplies an ordinary
boundary.  The limit in which that rim shrinks, however, is not automatically
the spectrum of a regular complete cone.  Whether the limit is regular or
collapsing depends on which surface Hamiltonian is being used.

In Sec. \ref{sec:open} we establish the open-frustum spectrum and examine the
limit of a shrinking inner rim. In Sec. \ref{sec:capped} we close both rims
with spherical caps and determine how curvature binds the ground state.
Section \ref{sec:magnetic} follows that state as an axial field changes its
energy, angular momentum, and spatial distribution.
The closest precedents are Landau quantization on a
sphere \cite{AokiSuezawa1992} and on a cylindrical two-dimensional electron
gas \cite{FerrariBertoni2008}. The single-electron transition observed in semiconductor rings
\cite{Lorke2000} provides an experimental comparison. In the ordinary
parabolic Fock-Darwin problem \cite{Darwin1931}, the one-electron orbital
ground state has zero angular momentum at every finite field.
 This construction permits a clean comparison between
boundary-induced confinement and curvature-induced localization and, to our
knowledge, has not been developed for the tangent-continuously capped frustum
in the form presented here.  Throughout, the free-electron mass can be
replaced by a band effective mass when the Schr\"odinger description is
appropriate. Finally, we add that Dirac materials require a different surface Hamiltonian and are
not covered by the present model.

\section{Electron on an open conical frustum}
\label{sec:open}
We derive the allowed energies and probability densities for a frustum with
impenetrable rims, then examine what happens as the smaller rim shrinks to a
point. Take the symmetry axis as the Cartesian $z$ axis. The larger rim has
radius $a$ and lies in the plane $z=0$. The smaller rim has radius $b$ and
lies at $z=h$, where $h$ is the axial height and $0<b<a$. The electron moves
only on the lateral wall between them. The arclength $s$ along a straight
generator increases from zero at the smaller rim to the slant length $\ell$
at the larger rim. The azimuthal angle $\phi$ runs from zero to $2\pi$.
The radial and downward axial changes per unit slant length are denoted by
$\eta$ and $\chi$, respectively, and defined by
\begin{equation}
 \eta=\frac{a-b}{\ell},\
 \label{eq:pars}
\end{equation}
and
\begin{equation}
 \chi=\frac{h}{\ell},
\end{equation}
so that 
\begin{equation}
 \ell=\sqrt{h^2+(a-b)^2},
\end{equation}
and
\begin{equation}
\eta^2+\chi^2=1.
\end{equation}
If $\Psi(s,\phi)$ denotes the electron wavefunction, the hard-wall
conditions are
\begin{equation}
 \Psi(0,\phi)=\Psi(\ell,\phi)=0.\label{eq:bc}
\end{equation}
Writing $r(s)$ for the distance from the axis, the Cartesian position vector
$\boldsymbol X$ of a point on the wall is
\begin{equation}
 {\boldsymbol X}(s,\phi)=
 \left(r(s)\cos\phi,r(s)\sin\phi,h-\chi s\right),
 \label{eq:embedding}
\end{equation}
where $r(s)=b+\eta s$. The squared line element $dl^2$, surface area element $dA$, and scalar
Laplace-Beltrami operator $\Delta_\Sigma$ on the wall $\Sigma$ follow as
\begin{equation}
d l^2=d s^2+r(s)^2d\phi^2, 
\end{equation}
\begin{equation}
d A=r(s)d sd\phi,
\end{equation}
and
\begin{align}
 \Delta_\Sigma=\frac{\partial^2}{\partial s^2}
 +\frac{\eta}{r}\frac{\partial}{\partial s}
 +\frac{1}{r^2}\frac{\partial^2}{\partial\phi^2}.
 \label{eq:LB}
\end{align}
The principal curvatures along a generator and a parallel circle are
$k_s=0$ and $k_\phi=\chi/r$, respectively. The mean curvature $H_M$
and the Gaussian curvature $K$ therefore satisfy
\begin{equation}
 H_M=\frac{k_s+k_\phi}{2}=\frac{\chi}{2r},
\end{equation}
and
\begin{equation}
 K=k_s k_\phi=0.
\end{equation}
For a free electron of mass $m_e$ moving on the surface $\Sigma$,
the intrinsic Hamiltonian $\widehat H_{\rm int}$, which represents
the electron's kinetic energy, is
\begin{equation}
 \widehat H_{\rm int}=-\frac{\hbar^2}{2m_e}\Delta_\Sigma ,
 \label{eq:Hint}
\end{equation}
where $\Delta_\Sigma$ is the Laplace-Beltrami operator associated
with the surface metric.
If a three-dimensional electron is confined to a thin layer and the
zero-thickness limit is taken, the da Costa potential must be included:
\begin{align}
 \widehat H_{\rm TL}
 =-\frac{\hbar^2}{2m_e}\Delta_\Sigma+V_g,
\end{align}
where the geometric potential is given by
\begin{equation}
    V_g=-\frac{\hbar^2}{2m_e}\left(H_M^2-K\right)
 =-\frac{\hbar^2}{2m_e}\frac{\chi^2}{4r^2}.
 \label{eq:Vg}
\end{equation}
Both Hamiltonians contain the same surface kinetic-energy operator.
The thin-layer Hamiltonian also contains the attractive geometric
potential $V_g$, whose magnitude increases toward the smaller rim.

The angular momentum about the axis is $m\hbar$, where $m$ is an integer.
At fixed $m$, label the radial levels by $n=1,2,\ldots$ in order of increasing
energy $E_{nm}$. Rotational symmetry separates the radial amplitude $R_{nm}$
from the angular dependence,
\begin{equation}
 \Psi_{nm}(s,\phi)=\frac{e^{im\phi}}{\sqrt{2\pi}}R_{nm}(s),
 \qquad m=0,\pm1,\pm2,\ldots .
 \label{eq:sep}
\end{equation}
In the absence of a magnetic field, the radial equation depends on $m$
only through $m^2$. Thus, for each radial quantum number $n$, states
with opposite nonzero angular momenta have the same energy,
$E_{n,m}=E_{n,-m}$. To write the radial equations in a compact form,
we define $C=\hbar^2/(2m_e)$ and denote the energy eigenvalue $E$
in units of $C$ by $\lambda=E/C$. With primes denoting $s$ derivatives, the radial equations are
\begin{align}
 R''+\frac{\eta}{r}R'
 +\left(\lambda-\frac{m^2}{r^2}\right)R&=0
 &&\text{(intrinsic)},\label{eq:Rint}
\end{align}
and 
\begin{align}
 R''+\frac{\eta}{r}R'
 +\left[\lambda-\frac{m^2-\chi^2/4}{r^2}\right]R&=0
 &&\text{(thin-layer)}.\label{eq:Rtl}
\end{align}
For $a>b$, the relation $r=b+\eta s$ gives $d/ds=\eta\,d/dr$.
In terms of $r$, both radial equations take the Bessel form
\[
 \frac{d^2R}{dr^2}+\frac{1}{r}\frac{dR}{dr}
 +\left(q^2-\frac{\nu^2}{r^2}\right)R=0,
\]
where $q^2=E/(C\eta^2)$ and $\nu$ is the order of the Bessel
functions. Its value depends on the surface Hamiltonian, i.e.,
\begin{equation}
 \nu_{\rm int}=\frac{|m|}{\eta},\qquad
 \nu_{\rm TL}^2=\frac{m^2-\chi^2/4}{\eta^2}.
 \label{eq:orders}
\end{equation}
For $E>0$, let $q$ denote the positive radial wave number.
A solution that vanishes at the inner rim $r=b$ is given by
\begin{equation}
 F_\nu(q,r)=J_\nu(qr)Y_\nu(qb)-Y_\nu(qr)J_\nu(qb),
 \label{eq:F}
\end{equation}
where $J_\nu$ and $Y_\nu$ are the Bessel functions of the first
and second kinds, respectively.
The allowed values of $q$, i.e.,
$q_{nm}$ follow from the outer rim, which gives the exact quantization condition
\begin{equation}
 J_\nu(qa)Y_\nu(qb)-Y_\nu(qa)J_\nu(qb)=0,
 \label{eq:quant}
\end{equation}
yielding the energy spectrum given by
\begin{equation}
 E_{nm}=C\eta^2q_{nm}^{\,2}.
 \label{eq:equant}
\end{equation}
We note that, in the thin-layer $m=0$ sector, $\nu$ is imaginary for $h>0$.
For $\nu=i\zeta_b$, where $\zeta_b=\chi/(2\eta)>0$, the cross product in Eq. \eqref{eq:quant} is even in
$\nu$ and therefore real for real $q$, so the quantization condition remains
a real equation. Equivalently, Dunster's real pair of Bessel functions of
imaginary order \cite{Dunster1990} may be used.
Equation \eqref{eq:quant} still applies to positive energies by analytic
continuation. Negative energies can be represented by $q=i\kappa$, with $\kappa>0$ the inverse radial decay length, and
modified Bessel functions.

The circular strip between $s$ and $s+ds$ has area $2\pi r(s)\,ds$.
Since the angular factor in Eq. \eqref{eq:sep} is normalized, the
probability of finding the electron in this strip is
$r(s)|R(s)|^2\,ds$. It is therefore natural to absorb the radial
weight into the wavefunction by defining
\begin{equation}
 u(s)=\sqrt{r(s)}\,R(s).
\end{equation}
Then $|u(s)|^2$ is the probability density per unit slant length.
The same substitution removes the first derivative from the radial
equations, giving the one-dimensional Schr\"odinger form given by
\begin{align}
 \left[-\frac{d^2}{ds^2}
 +\frac{m^2-\eta^2/4}{r(s)^2}\right]u
 &=\lambda u &&\text{(intrinsic)},\label{eq:uint}
\end{align}
and 
\begin{align}
 \left[-\frac{d^2}{ds^2}
 +\frac{m^2-1/4}{r(s)^2}\right]u
 &=\lambda u &&\text{(thin-layer)}.\label{eq:utl}
\end{align}
The boundary and normalization conditions are $u(0)=u(\ell)=0$, and 
\begin{equation}
 \int_0^\ell |u(s)|^2d s=1,
\end{equation}
respectively, and consequently the normalized wavefunction is expressed as
\begin{equation}
 \Psi_{nm}(s,\phi)=
 \frac{e^{im\phi}}{\sqrt{2\pi r(s)}}u_{nm}(s).
 \label{eq:Psi}
\end{equation}
Equivalently, if $R=N F_\nu$ with normalization constant $N$, then
\begin{equation}
 |N|^{-2}=\frac{1}{\eta}\int_b^a r\,|F_\nu(q,r)|^2d r.
\end{equation}

We express the small radius and the height through the ratios $\beta$ and $H$, and energies as $\ee_{nm}$ in units of $E_a$, defined by $\beta=\frac ba$, $H=\frac ha$ and $\ee_{nm}=\frac{E_{nm}}{E_a}$ where $E_a=\frac{\hbar^2}{2m_ea^2}$.
Numerically, for an electron we calculate
\begin{equation}
 E_a=\frac{38.0998}{[a\ ({\rm nm})]^2}\ {\rm meV},
\end{equation}
so that for $a=10$ nm it gives $E_a=0.380998$ meV.

For an angular-momentum eigenstate, the probability density is uniform
around each circle of fixed $s$. The probability of finding the electron
in a surface element $dA=r(s)\,ds\,d\phi$ is $p_A(s,\phi)\,dA$, where
\begin{equation}
 p_A(s,\phi)=|\Psi(s,\phi)|^2=\frac{|u(s)|^2}{2\pi r(s)}.
\end{equation}
To find the probability in the entire circular strip between $s$ and
$s+ds$, we integrate over the azimuthal angle $\phi$. This probability
is $p_s(s)\,ds$, where $p_s$ is the density per unit slant length, i.e.,
\begin{equation}
 p_s(s)=\int_0^{2\pi} p_A(s,\phi)\,r(s)\,d\phi
       =|u(s)|^2,
 \label{eq:prob}
\end{equation}
and indeed
\begin{equation}
 \int_0^\ell p_s(s)\,ds=1.
 \label{eq:prob}
\end{equation}
The first quantity is probability per unit surface area, whereas $p_s$ gives
the probability per unit slant length. For $x=s/\ell$, the normalized plotted
density is $p_x(x)=\ell|u(\ell x)|^2$. Moreover, the $n$th radial state has $n-1$
interior nodes, a complex state $e^{im\phi}$ has uniform angular density, and
real combinations proportional to $\cos(m\phi)$ or $\sin(m\phi)$ have angular
lobes.

In a particular limit, when $b=a$ and $h>0$, the wall is a cylinder of radius $a$ and height $h$. Accordingly, in terms of its axial coordinate $0\le z\le h$, the normalized states are
\begin{equation}
 \Psi_{nm}(z,\phi)=\frac{1}{\sqrt{\pi ah}}
 \sin\left(\frac{n\pi z}{h}\right)e^{im\phi},
\end{equation}
whose intrinsic and thin-layer energy spectra are
\begin{align}
 E_{nm}^{\rm int}
 =C\left[\left(\frac{n\pi}{h}\right)^2+\frac{m^2}{a^2}\right],
\end{align}
and 
\begin{align}
 E_{nm}^{\rm TL}
 &=C\left[\left(\frac{n\pi}{h}\right)^2+
 \frac{m^2-1/4}{a^2}\right],
\end{align}
respectively.
We clearly observe that the thin-layer energy spectrum contains the cylinder curvature shift $-C/(4a^2)$.

When $h=0$, the wall becomes a flat annulus with inner radius $b$ and outer radius $a$. Here $\eta=1$, $\chi=0$, and $V_g=0$. Therefore, the two Hamiltonians coincide.

In another particular limit, shrinking the inner rim to a point at fixed $a,h$ gives a complete cone with one hard outer rim whose radial slope is given by
\begin{equation}
 \eta_0=\frac{a}{\sqrt{a^2+h^2}}.
\end{equation}
The natural regular apex condition eliminates $Y_\nu$. If $j_{\nu,n}$ is the
$n$th positive zero of $J_\nu$, then we find
\begin{align}
 E_{nm}^{\rm int}(b=0)
 =\frac{C\eta_0^2}{a^2}j_{|m|/\eta_0,n}^{\,2},\label{eq:fullE}
\end{align}
and
\begin{align}
 \Psi_{nm}
 =\frac{e^{im\phi}}{\sqrt{2\pi}}
 \frac{\sqrt{2\eta_0}}
 {a|J_{\nu+1}(j_{\nu,n})|}
 J_\nu\left(j_{\nu,n}\frac{r}{a}\right),
 \label{eq:fullPsi}
\end{align}
where $\nu=|m|/\eta_0$. For $m=0$, the surface density tends to a finite constant at the apex, but
the probability in $[r,r+d r]$ is proportional to $r|R|^2d r$ and
vanishes linearly. For $m\ne0$, it vanishes as
$r^{2|m|/\eta_0+1}d r$ and consequently the intrinsic electron does not localize at
the apex.

For $h=a$, $\eta_0=1/\sqrt2$ and
\begin{equation}
 \frac{E_{10}^{\rm int}}{E_a}
 =\eta_0^2j_{0,1}^2=2.891592981,
\end{equation}
where 
\begin{equation}
 E_a=\frac{\hbar^2}{2m_ea^2}.
\end{equation}
 Table \ref{tab:fullcone} gives the
ground-state probability contained in small neighborhoods of the apex.
\begin{table}[tb]
\centering
\caption{Probability of finding the electron within cylindrical radius
$r_0$ of the cone axis in the intrinsic ground state of the complete
cone with $h=a$.}
\label{tab:fullcone}
\renewcommand{\arraystretch}{1.12}
\begin{tabular}{cc}
\toprule
$r_0/a$ & $P(r<r_0)$ \\
\midrule
$0.01$ & $0.000371$ \\
$0.05$ & $0.009242$ \\
$0.10$ & $0.036571$ \\
$0.20$ & $0.140076$ \\
\bottomrule
\end{tabular}
\end{table}
A shrinking Dirichlet inner rim converges to this regular spectrum away from
the apex. In the axisymmetric sector the convergence is only logarithmic. For $m=0$ the
reduced intrinsic potential $-\eta^2/(4r^2)$ in Eq. \eqref{eq:uint} has
exactly the critical inverse-square coupling, and a small Dirichlet hole of
proper radius $b/\eta_0$ at the apex raises the eigenvalue, to leading order
\cite{Ozawa1981}, by
\begin{equation}
 \Delta\ee_{10}\simeq
 \frac{2\eta_0^2}{J_1(j_{0,1})^2\ln(a/b)} .
 \label{eq:logshift}
\end{equation}
Here $\Delta\ee_{10}=\ee_{10}(b)-\ee_{10}(0)$ is the excess energy relative to the complete cone. For $h=a$, the prefactor is $3.710$. The exact excess
$\ee_{10}(b)-\ee_{10}(0)$ is $0.992$, $0.629$, $0.291$, and $0.140$ at
$b/a=10^{-2}$, $10^{-3}$, $10^{-6}$, and $10^{-12}$, so that
$\Delta\ee_{10}\ln(a/b)$ decreases slowly from $4.57$ to $3.86$ toward the
limit $3.71$. For any realistic inner radius, the open intrinsic frustum
therefore remains appreciably above the complete-cone spectrum. For $|m|>0$, the small-argument Bessel expansions instead give
$J_\nu(qb)/Y_\nu(qb)=O((qb)^{2\nu})$ at fixed cone angle.
Along the fixed-$a,h$ family there is also an $O(b/a)$ change in $\eta$,
which affects both the Bessel order and the energy scale.
Alternative self-adjoint apex conditions represent extra point
defect physics and are not included here.

To understand how the shrinking inner rim affects the thin-layer ground
state, consider the axisymmetric channel ($m=0$). In this channel,
Eq. \eqref{eq:utl} contains the attractive term $-1/(4r^2)$. On the
complete cone, let $x$ denote the distance from the apex measured along
a generator. Since $r=\eta_0 x$, the reduced operator becomes
\begin{equation}
 -\frac{d^2}{dx^2}-\frac{1}{4\eta_0^2 x^2}.
 \label{eq:fall}
\end{equation}
For every $h>0$, the slope $\eta_0=a/\sqrt{a^2+h^2}$ is less than one.
The strength of the inverse-square attraction therefore exceeds the
critical value $1/4$. In the ideal sharp-tip model, states concentrated
ever closer to the apex can have arbitrarily negative energy.
As the inner rim shrinks, the thin-layer ground state becomes localized
near the apex. Hence, the probability contained in any fixed neighborhood of
the tip approaches one as $b\to0$. Its energy simultaneously tends to
$-\infty$, so the ideal sharp cone has no ground state.

On a finite frustum, the inner rim cuts off this attraction at $r=b$,
so the ground energy remains finite. We can determine exactly when it
first becomes negative as $b$ decreases. At the threshold, the energy
is zero, and the radial solution must vanish at both rims without a node
between them.

The exact onset of a negative ground energy on a finite frustum follows by
setting $E=0$. The axisymmetric solution is proportional to
\begin{equation}
 \sin\left[\frac{h}{2(a-b)}\ln\left(\frac{r}{b}\right)\right],
\end{equation}
so the first zero-energy state obeys
\begin{equation}
 \frac{h}{a}\ln\left(\frac{a}{b}\right)
 =2\pi\left(1-\frac{b}{a}\right).
 \label{eq:threshold}
\end{equation}
Because the interval $b\le r\le a$ is finite and this solution is
bounded, it is a genuine normalizable eigenfunction satisfying both
Dirichlet conditions. It has no interior node, so it is the ground state,
and Eq. \eqref{eq:threshold} marks exactly where the thin-layer ground
energy changes sign.
Representative critical values are listed in Table \ref{tab:threshold}.
\begin{table}[tb]
\centering
\caption{Critical radius ratio $\beta_{\rm crit}=b/a$ at which the
thin-layer ground-state energy vanishes for an open frustum of
dimensionless height $H=h/a$.}
\label{tab:threshold}
\renewcommand{\arraystretch}{1.12}
\begin{tabular}{cc}
\toprule
$H$ & $\beta_{\rm crit}$ \\
\midrule
$0.25$ & $1.2162\times10^{-11}$ \\
$0.50$ & $3.4875\times10^{-6}$  \\
$1$    & $0.001889748$          \\
$2$    & $0.050670790$          \\
$4$    & $0.374164168$          \\
$6$    & $0.911234324$          \\
\bottomrule
\end{tabular}
\end{table}
For $0<\beta<1$, negative energy occurs for $H>H_{\rm crit}$, where
\begin{equation}
 H_{\rm crit}=\frac{2\pi(1-\beta)}{\ln(1/\beta)}.
\end{equation}

Here $H_{\rm crit}$ increases from zero to $2\pi$ as $\beta$ increases
from zero to one. Thus $H\geq2\pi$ gives negative energy for every
$0<\beta<1$.

For asymptotically small $b$, put $\zeta=h/(2a)$ and let $x_1(\zeta)$ denote
the largest positive zero of $K_{i\zeta}(x)$. The localized ground state has
$R\propto K_{i\zeta}(\kappa r)$ and, to leading order in $b/a$, we get
\begin{equation}
 E_{10}^{\rm TL}\sim
 -C\eta_0^2\frac{x_1(\zeta)^2}{b^2}.
 \label{eq:asymptotic}
\end{equation}
(We note that the leading-order expression uses the $b=0$ values $\eta_0$ and
$\zeta=h/(2a)$. At finite $b$ the exact values $\eta$ and
$\chi/(2\eta)=h/[2(a-b)]$ differ from them by relative amounts $O(b/a)$).
For $h=a$, $x_1(1/2)=0.0022924053\ldots$, giving
\begin{equation}
 \frac{E_{10}^{\rm TL}}{E_a}
 \sim-\frac{2.6276\times10^{-6}}{(b/a)^2}.
\end{equation}
For $h=a$, Table \ref{tab:apexprob} shows how the thin-layer ground
state concentrates near the apex as the inner radius $b$ decreases.
Reducing $b/a$ from $10^{-3}$ to $10^{-4}$ raises the probability
within the same region, $r<0.1a$, from $17.8\%$ to $98.0\%$.

\begin{table}[tb]
\centering
\caption{Probability of finding the electron at cylindrical radius
$r<0.1a$ in the thin-layer ground state of the open frustum for $h=a$.}
\label{tab:apexprob}
\renewcommand{\arraystretch}{1.12}
\begin{tabular}{cc}
\toprule
$b/a$ & $P(r<0.1a)$ \\
\midrule
$10^{-3}$         & $0.178$ \\
$5\times10^{-4}$ & $0.398$ \\
$2\times10^{-4}$ & $0.820$ \\
$10^{-4}$         & $0.980$ \\
\bottomrule
\end{tabular}
\end{table}

The two probability densities give complementary views of this
localization. For sufficiently small $b/a$, the probability per unit
area peaks at $r\simeq23.3b$. The probability per unit slant length
peaks farther out, at $r\simeq124.4b$, because integrating around a
ring weights the surface density by its circumference $2\pi r$.
Both peak radii therefore shrink in proportion to $b$. More generally,
the limiting ground-state profile implies that, for any fixed radius
$0<r_0<a$, the probability $P(r<r_0)$ tends to one as $b/a\to0$
at fixed $a$.

The divergence is an artifact of extrapolating a perfectly sharp,
zero-thickness model to arbitrarily short distances. Tip rounding, finite
surface thickness, atomic structure, or a detailed normal confining potential
must supply a physical cutoff.

These scales can be made quantitative. The thin-layer reduction requires
the confinement thickness $d$ to be small compared with the smallest local
radius of curvature, which near the small rim is $r/\chi\simeq b/\chi$. For
$h=a$ the threshold \eqref{eq:threshold} is reached at
$b=1.89\times10^{-3}a$, i.e., $b\simeq0.019$ nm for $a=10$ nm and
$b\simeq1.9$ nm even for $a=1 \mu$m. The asymptotic regime of
Eq. \eqref{eq:asymptotic} lies deeper still. For a layer of thickness $d$, negative open-frustum energy and scale
separation require an overlap interval $\chi\,d/a\ll b/a$, and $H>H_{\rm crit}(b/a)$.
For $H<2\pi$ the latter condition reads $b/a<\beta_{\rm crit}(H)$.
Access to this interval depends on $a/d$ as well as $H$. For example, at
$H=4$ and $6$ the respective thresholds are $0.374$ and $0.911$,
leaving an appreciable interval for sufficiently thin layers. The closed
surface has a different sign criterion, derived in Sec. \ref{sec:capped}.

For $h=a$, the thin-layer ground-state energy crosses zero at
$b/a\simeq 0.00189$, as given by Eq. \eqref{eq:threshold}.
At $b/a=0.001$, the numerical value is already
$\varepsilon_{10}^{\rm TL}\simeq-2.43998$.
The intrinsic ground-state energy remains positive as the inner rim
shrinks. For the complete cone ($b=0$), regularity of the radial
wavefunction at the apex selects the solution in Eq. \eqref{eq:fullE},
which gives $\varepsilon_{10}^{\rm int}\simeq 2.89159$ for $h=a$.

\begin{table}[tb]
\centering
\caption{Dimensionless energies $\ee_{nm}=E_{nm}/E_a$ for the open
frustum with $h=a$, listed in order of increasing radius ratio
$\beta=b/a$. The case $\beta=1$ is the cylindrical limit.}
\label{tab:open}
\renewcommand{\arraystretch}{1.12}
\begin{tabular}{crrrr}
\toprule
$\beta$ & $\ee_{10}$ & $\ee_{20}$ & $\ee_{11}$ & $\ee_{12}$ \\
\midrule
\multicolumn{5}{c}{Intrinsic Hamiltonian} \\
\addlinespace[2pt]
0.01 & 3.88316 & 17.88391 &  9.54300 & 18.94871 \\
0.05 & 4.45467 & 19.58496 &  9.33242 & 18.60322 \\
0.20 & 5.68255 & 23.65444 &  8.95050 & 17.18489 \\
0.50 & 7.80266 & 31.48479 &  9.65467 & 15.10693 \\
0.80 & 9.47808 & 37.94802 & 10.71832 & 14.43485 \\
1.00 & 9.86960 & 39.47842 & 10.86960 & 13.86960 \\
\midrule
\multicolumn{5}{c}{Thin-layer Hamiltonian} \\
\addlinespace[2pt]
0.01 & 2.26073 & 15.22804 &  9.02166 & 18.60940 \\
0.05 & 3.55297 & 18.23181 &  8.80584 & 18.25391 \\
0.20 & 5.15022 & 23.00095 &  8.47500 & 16.80481 \\
0.50 & 7.43010 & 31.09314 &  9.28569 & 14.74812 \\
0.80 & 9.17984 & 37.64812 & 10.42024 & 14.13728 \\
1.00 & 9.61960 & 39.22842 & 10.61960 & 13.61960 \\
\bottomrule
\end{tabular}
\end{table}
Table \ref{tab:open} shows how the spectrum changes as the inner rim
narrows at fixed $h=a$. In both models, the two axisymmetric levels
($m=0$) decrease in energy as $\beta=b/a$ decreases. The attractive
geometric potential lowers every thin-layer level relative to its
intrinsic counterpart. For the ground state, this difference grows as
the smaller rim exposes a region of stronger curvature.

The angular states show a different trend. In both models, the
$m=1$ energy reaches its lowest tabulated value at $\beta=0.20$ and
then rises as the rim narrows further. The $m=2$ energy rises throughout
the range shown. These trends reflect two competing effects: narrowing
the rim lengthens the frustum along its slope, which reduces radial
confinement, while the centrifugal term $m^2/r^2$ makes small radii
increasingly costly for states with nonzero angular momentum.

\begin{figure*}[tbp]
\centering
\includegraphics[width=.96\textwidth]{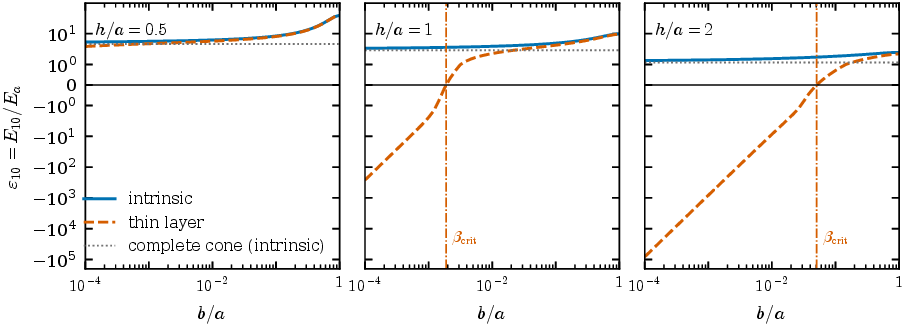}
\caption{Dimensionless ground-state energy versus $b/a$ for $h/a=0.5$, $1$,
and $2$ (left to right). Solid: intrinsic; dashed: thin layer. The dotted
line is the complete-cone intrinsic limit $\eta_0^2j_{0,1}^2$, which is
approached only logarithmically [Eq. \eqref{eq:logshift}]; the dash-dotted
line marks $\beta_{\rm crit}$ of Eq. \eqref{eq:threshold}. For $h/a=0.5$,
$\beta_{\rm crit}=3.5\times10^{-6}$ lies outside the plotted range. The
symmetric logarithmic vertical scale displays both signs.}
\label{fig:beta}
\end{figure*}

\begin{figure*}[tbp]
\centering
\includegraphics[width=.96\textwidth]{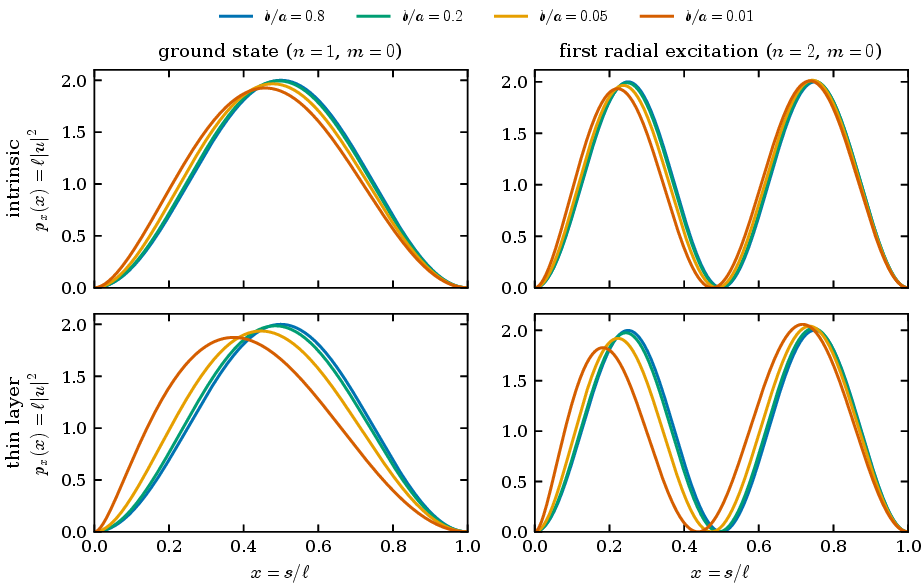}
\caption{Normalized marginal density $p_x=\ell|u|^2$ for the ground state and
first radial excitation at $h=a$, for $b/a=0.8$, $0.2$, $0.05$, and
$0.01$.}
\label{fig:density}
\end{figure*}

\begin{figure*}[tbp]
\centering
\includegraphics[width=.49\textwidth]{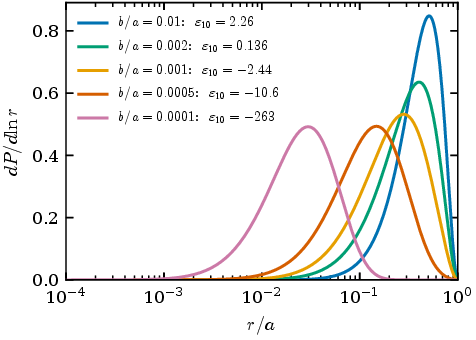}
\caption{Thin-layer axisymmetric ground state near the sharp-apex limit for
$h=a$. The density shown is normalized with respect to $d\ln r$,
$dP/d\ln r=r^2|R|^2/\eta$; the legend gives the corresponding
dimensionless energies.}
\label{fig:apex}
\end{figure*}

Figure \ref{fig:beta} follows the ground-state energy continuously from the
cylindrical endpoint $\beta=1$ toward the sharp-apex regime. The intrinsic
energy approaches a finite full-cone limit, whereas the thin-layer energy
crosses zero at the threshold in Eq. \eqref{eq:threshold} and subsequently
decreases without bound. The marginal densities in Fig. \ref{fig:density}
show the corresponding redistribution along the generator. Radially excited
states retain their node count, while the thin-layer ground state develops a
progressively narrower peak near the small rim. The logarithmic-coordinate
view in Fig. \ref{fig:apex} resolves the asymptotic localization scale, which
would be difficult to see on a linear radial axis.

\begin{figure*}[t]
\centering
\includegraphics[width=.96\textwidth]{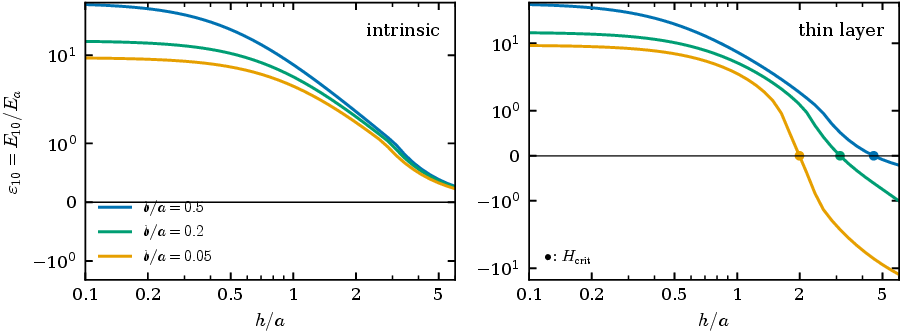}
\caption{Ground-state energy versus $h/a$ for fixed $b/a$. Increasing the
height lowers the kinetic energy and strengthens thin-layer curvature binding.
Dots on the thin-layer panel mark $H_{\rm crit}$ from
Eq. \eqref{eq:threshold}.}
\label{fig:height}
\end{figure*}

Table \ref{tab:height} gives the ground-state energies for fixed $\beta=0.2$.
\begin{table}[tb]
\centering
\caption{Dimensionless ground-state energies $\ee_{10}=E_{10}/E_a$
for the intrinsic and thin-layer Hamiltonians as the height ratio
$H=h/a$ increases at fixed radius ratio $\beta=b/a=0.2$.}
\label{tab:height}
\renewcommand{\arraystretch}{1.12}
\begin{tabular}{crr}
\toprule
$H$ & $\ee_{10}^{\rm int}$ & $\ee_{10}^{\rm TL}$ \\
\midrule
0.25 & 13.26601 & 13.18903 \\
0.50 & 10.47121 & 10.22771 \\
1.00 &  5.68255 &  5.15022 \\
2.00 &  2.00849 &  1.23346 \\
4.00 &  0.56006 & $-0.42640$ \\
\bottomrule
\end{tabular}
\end{table}
Equation \eqref{eq:threshold} gives $H_{\rm crit}=3.123\ldots$ at
$\beta=0.2$, consistently with the table. Figure \ref{fig:height} shows that
increasing $h$ lengthens the generator and lowers the kinetic confinement
energy in both theories. At the same time it increases $\chi$ and therefore
strengthens the thin-layer geometric attraction, so the two predictions
separate most strongly for tall frusta.

\section{Electron on a frustum closed by spherical caps}
\label{sec:capped}

We now join a piece of a sphere to each rim and allow the electron to
move across both joins. We first determine the two caps from the frustum
geometry, then match the wavefunction across the joins and compare the
lowest energies and densities with those of the open surface. A circular rim of radius $r_0$ can belong to infinitely many spherical
caps, so $a$, $b$, and $h$ do not determine a closure unless an additional
geometric condition is imposed. The natural condition for a surface
Hamiltonian is continuity of the tangent plane. It avoids a circular ridge and
fixes both spherical radii and both opening angles uniquely.

For $h>0$, let $\theta_0$ be the polar angle at the smaller rim measured from the small-cap pole, and let $\mathcal R_b$ and $\mathcal R_a$ denote the radii of the spheres meeting the smaller and larger rims. To see how the frustum determines the two caps, consider a cross
section through the symmetry axis. The conical wall appears as a
straight line, and each spherical cap appears as a circular arc. At
each rim, the arc and the line share a tangent, so the radius drawn
from the sphere center to the rim is perpendicular to the conical
wall.

Let $\theta_0$ be the acute angle between this radius and the symmetry
axis. The wall moves outward by $a-b$ and downward by $h$ over its
slant length $\ell$. Perpendicularity therefore gives
$\cos\theta_0=(a-b)/\ell=\eta$ and $\sin\theta_0=h/\ell=\chi$.
For a sphere of radius $\mathcal R$, the distance from the rim to the
axis is the horizontal projection $\mathcal R\sin\theta_0$. Setting
this distance equal to $b$ at the smaller rim and $a$ at the larger
rim fixes the two sphere radii,
\begin{equation}
 \theta_0=\arccos\eta=\arcsin\chi,
 \label{eq:cappars}
\end{equation}
\begin{equation}
 \mathcal R_b=\frac{b}{\chi},\qquad
\end{equation}
and
\begin{equation}
 \mathcal R_a=\frac{a}{\chi}.
\end{equation}
The small rim is closed by the minor cap of the sphere $\mathcal R_b$, with
opening angle $\alpha_b=\theta_0$. At the large rim, tangent continuity selects
\begin{equation}
 \alpha_a=\pi-\theta_0>\frac{\pi}{2},
 \label{eq:majorcap}
\end{equation}
namely the \emph{major} cap of the sphere $\mathcal R_a$.  This choice is forced by tangent
continuity. Two minor caps would make the
circumferential radius turn from increasing on the cone to decreasing on the
large cap with a discontinuous tangent.

\begin{figure}[tbp]
\centering
\includegraphics[width=.5\textwidth]{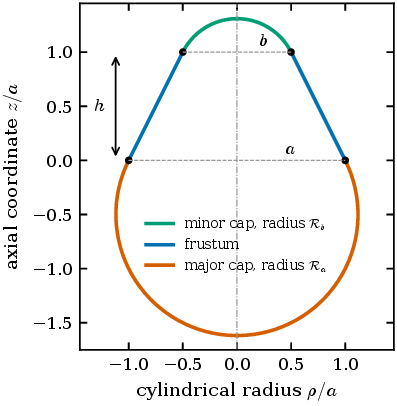}
\caption{Meridional section of the tangent-continuous closure for $b/a=0.5$
and $h/a=1$, drawn in the orientation of Eq. \eqref{eq:embedding}: the
small rim lies at $z=h$ and the large rim at $z=0$. Tangency fixes the
smaller minor cap (radius $\mathcal R_b=b/\chi$) and the larger major
cap (radius $\mathcal R_a=a/\chi$).
Rotating the profile about the $z$ axis gives the closed surface.}
\label{fig:closedgeometry}
\end{figure}

The meridian is the profile in a plane through the symmetry axis. Let $\sigma$ be arclength from the pole of the small cap to the pole of the
large cap. The two cap arclengths $L_b,L_a$ and the total pole-to-pole arclength $L$ are
\begin{equation}
 L_b={\cal R}_b\theta_0,
\end{equation}
\begin{equation}
 L_a={\cal R}_a(\pi-\theta_0),
\end{equation}
and
\begin{equation}
 L=L_b+\ell+L_a.
\end{equation}
Moreover, let $\rho(\sigma)$ be the distance to the symmetry axis along this meridian. The metric over the entire closed surface is
\begin{equation}
 d l^2=d\sigma^2+\rho(\sigma)^2d\phi^2,
\end{equation}
where
\begin{equation}
\rho(\sigma)=
\begin{cases}
 {\cal R}_b\sin(\sigma/{\cal R}_b),
       &0\leq\sigma\leq L_b,\\[2mm]
 b+\eta(\sigma-L_b),
       &L_b\leq\sigma\leq L_b+\ell,\\[2mm]
 {\cal R}_a\sin\!\left[
 \pi-\theta_0-\dfrac{\sigma-L_b-\ell}{{\cal R}_a}\right],
       &L_b+\ell\leq\sigma\leq L .
\end{cases}
\label{eq:rhoClosed}
\end{equation}
At the two joins, we get
\begin{equation}
 \rho'(L_b^-)=\rho'(L_b^+)=\eta,
\end{equation}
and
\begin{equation}
 \rho'[(L_b+\ell)^-]=\rho'[(L_b+\ell)^+]=\eta,
\end{equation}
that imply the composite surface is $C^1$ and piecewise $C^2$. Its meridional
curvature has a finite jump at each join, but there is no angular cusp. A
microscopic model may replace each jump by a narrow $C^2$ interpolation.
Figure \ref{fig:closedgeometry} shows a representative meridional section.

For the global metric, the Laplace-Beltrami operator is given by
\begin{equation}
 \Delta_\Sigma=
 \frac{\partial^2}{\partial\sigma^2}
 +\frac{\rho'}{\rho}\frac{\partial}{\partial\sigma}
 +\frac{1}{\rho^2}\frac{\partial^2}{\partial\phi^2}.
\end{equation}
On either spherical cap the two principal curvatures are equal,
so $H_M^2-K=0$. Consequently, the intrinsic and thin-layer Hamiltonians
coincide on the caps. In the piecewise thin-layer model, the geometric
potential is therefore given by
\begin{equation}
 \frac{V_g(\sigma)}{C}=
\begin{cases}
 0, & 0<\sigma<L_b,\\[1mm]
 -\dfrac{\chi^2}{4\rho(\sigma)^2},
       & L_b<\sigma<L_b+\ell,\\[2mm]
 0, & L_b+\ell<\sigma<L,
\end{cases}
\qquad C=\frac{\hbar^2}{2m_e}.
\label{eq:closedVg}
\end{equation}
The value assigned at either join has no spectral consequence because each
join has zero surface measure.
We use this piecewise potential as the effective surface model. Resolving a
junction of finite width would require specifying the interpolating
meridian, which changes both the metric and the principal curvatures.

At fixed $m$, let $j=1,2,\ldots$ label successive meridional eigenstates
and $R_{jm}$ their meridional amplitudes. Writing
\begin{equation}
 \Psi_{jm}(\sigma,\phi)
 =\frac{e^{im\phi}}{\sqrt{2\pi}}R_{jm}(\sigma)
\end{equation}
gives the self-adjoint Sturm-Liouville problem
\begin{equation}
 -\frac{1}{\rho}\frac{d}{d\sigma}
       \left(\rho\frac{d R}{d\sigma}\right)
 +\frac{m^2}{\rho^2}R+\frac{V_g}{C}R
 =\lambda R,\qquad \lambda=\frac{E}{C}.
\label{eq:closedSL}
\end{equation}
Regularity at either pole requires $R$ to remain finite for $m=0$ and
$R=O(\rho^{|m|})$ for $m\ne0$. Since $\rho$ is continuous and nonzero at the
joins, the weak form of Eq. \eqref{eq:closedSL} gives
\begin{equation}
 [R]_{\rm join}=0,\qquad
 \left[\frac{d R}{d\sigma}\right]_{\rm join}=0.
\label{eq:closedmatch}
\end{equation}
There are no hard-wall conditions and no physical edge states. As before,
$m$ and $-m$ are degenerate.

Let us define $\mu=|m|$, $k^2=\lambda$, and $q=k/\eta$. On cap
$i\in\{a,b\}$ define the generally noninteger degree $\gamma_i$ by
\begin{equation}
 \gamma_i(\gamma_i+1)=k^2{\cal R}_i^2
\end{equation}
and the pole-regular solution
\begin{equation}
 {\cal P}_i(\theta;k)
 =\mathsf{P}_{\gamma_i(k)}^{-\mu}(\cos\theta),
\label{eq:capLegendre}
\end{equation}
in which $\mathsf P$ is the Ferrers function on $-1<\cos\theta<1$.
With $\theta$ the polar angle measured from the corresponding pole and $\Gamma$ the gamma function, its behavior at the pole is $(\theta/2)^\mu/\Gamma(1+\mu)$,
with leading coefficient independent of the degree. This normalization
keeps the cap column nonzero even when $\gamma_i$ is an integer less than
$\mu$, where the positive-order function vanishes identically.
On the conical part, the Bessel order is
\begin{equation}
 \nu=
\begin{cases}
 |m|/\eta,&\text{intrinsic},\\[1mm]
 \eta^{-1}\sqrt{m^2-\chi^2/4},&\text{thin-layer}.
\end{cases}
\label{eq:closedorder}
\end{equation}
Once more, we note that the square root is imaginary in the thin-layer $m=0$ sector. For convenience, we introduce the 
notations
\begin{align}
 P_b&={\cal P}_b(\theta_0;k),&
 D_b&=\frac{1}{{\cal R}_b}
 \left.\frac{\partial{\cal P}_b}{\partial\theta}\right|_{\theta_0},
\end{align}
and
\begin{align}
 P_a&={\cal P}_a(\pi-\theta_0;k),&
 D_a&=\frac{1}{{\cal R}_a}
 \left.\frac{\partial{\cal P}_a}{\partial\theta}\right|_{\pi-\theta_0}.
\end{align}
Also we set $J_x=J_\nu(qx)$, $Y_x=Y_\nu(qx)$ for $x=a,b$, with primes denoting
derivatives with respect to the Bessel argument.

For a given angular quantum number $m$ and energy $E$, we construct
the radial wavefunction $R(\sigma)$ by following the meridian from the
pole of the small cap to the pole of the large cap. On each spherical
cap, regularity at its pole selects the solution ${\cal P}_i(\theta;k)$,
where $i=b$ denotes the small cap and $i=a$ the large cap. On the
frustum, the cylindrical radius $\rho(\sigma)$ ranges from $b$ to $a$,
so both Bessel solutions are regular throughout this region. The radial
wavefunction thus has the form
\begin{equation}
 R(\sigma)=
 \begin{cases}
 N_b{\cal P}_b\!\left(\dfrac{\sigma}{{\cal R}_b};k\right),
   & 0\leq\sigma\leq L_b,\\[2mm]
 A J_\nu\!\left(q\rho(\sigma)\right)
 +B Y_\nu\!\left(q\rho(\sigma)\right),
   & L_b\leq\sigma\leq L_b+\ell,\\[2mm]
 N_a{\cal P}_a\!\left(\dfrac{L-\sigma}{{\cal R}_a};k\right),
   & L_b+\ell\leq\sigma\leq L .
 \end{cases}
 \label{eq:closedR}
\end{equation}
The polar angle on each cap is measured from its own pole. On the small
cap, the arclength from the pole is $\sigma$. On the large cap, it is
$L-\sigma$, so the polar angle decreases from $\pi-\theta_0$ at the
rim to zero at the pole. The coefficients $N_b$, $A$, $B$, and $N_a$
are the amplitudes of the regional solutions. At each rim, continuity
of $R$ and $dR/d\sigma$ relates the amplitudes on the two adjoining
pieces. These four matching conditions determine the allowed energies
and fix the relative amplitudes of each eigenstate up to normalization.
Applying Eq. \eqref{eq:closedmatch} produces four homogeneous equations.
Hence the exact closed-surface spectrum is determined by
\begin{equation}
\det{\mathsf M}_m(E)=0,
 \label{eq:closedquant}
\end{equation}
where
\begin{equation}
{\mathsf M}_m(E)=
\begin{pmatrix}
 P_b &-J_b&-Y_b&0\\
 D_b&-\eta qJ_b'&-\eta qY_b'&0\\
 0&J_a&Y_a&-P_a\\
 0&\eta qJ_a'&\eta qY_a'&D_a
\end{pmatrix}.
\label{eq:matchingmatrix}
\end{equation}
The sign of the last entry follows because the large-cap polar angle decreases
as the global arclength $\sigma$ increases. Equations
\eqref{eq:closedquant}-\eqref{eq:matchingmatrix} are the secular
equation for $a>b$ and $h>0$. The capped-cylinder case $a=b$ is obtained
continuously and has trigonometric solutions on its cylindrical segment. At
$E<0$, one sets $k=i\kappa$ and uses the analytic continuations of the
Legendre functions and modified Bessel functions. At $E=0$ the Bessel columns are replaced by the zero-energy cone
solutions $(r/b)^\nu$ and $(r/b)^{-\nu}$ for $\nu\ne0$, or by
$1$ and $\ln(r/b)$ for $\nu=0$. For imaginary order, their real and
imaginary parts give the equivalent cosine and sine basis.

Once a null vector $(N_b,A,B,N_a)$ of $\mathsf M_m$ is found, normalization
is fixed by
\begin{align}
1={}&{\cal R}_b^2\int_0^{\theta_0}
 \sin\theta\,|N_b{\cal P}_b(\theta;k)|^2d\theta \nonumber\\
&+\frac{1}{\eta}\int_b^a r
 |A J_\nu(qr)+B Y_\nu(qr)|^2d r \nonumber\\
&+{\cal R}_a^2\int_0^{\pi-\theta_0}
 \sin\theta\,|N_a{\cal P}_a(\theta;k)|^2d\theta .
\label{eq:closednorm}
\end{align}
Also, the surface and meridional probability densities are
\begin{equation}
 p_A=\frac{|R(\sigma)|^2}{2\pi},
\end{equation}
and
\begin{equation}
 p_\sigma(\sigma)=\rho(\sigma)|R(\sigma)|^2,
\end{equation}
where
\begin{equation}
 \int_0^L p_\sigma(\sigma)d\sigma=1.
\label{eq:closedprob}
\end{equation}
The total surface area is given by
\begin{equation}
 {\cal A}=2\pi{\cal R}_b^2(1-\eta)
 +\pi(a+b)\ell
 +2\pi{\cal R}_a^2(1+\eta).
\label{eq:closedarea}
\end{equation}
For the intrinsic Hamiltonian, as for the Laplace-Beltrami operator
on any compact surface, the exact ground state is
\begin{equation}
 \Psi_{10}^{\rm int}={\cal A}^{-1/2},
\label{eq:closedground}
\end{equation}
with
\begin{equation}
 E_{10}^{\rm int}=0.
\end{equation}
Its surface density is uniform, although its meridional density
$p_\sigma=2\pi\rho/{\cal A}$ is largest where the parallel circle is largest.
The small-cap probability is its area divided by $\mathcal A$ and therefore
vanishes as $b^2$ when $b\to0$. Closing the surface does not create intrinsic
ground-state localization.

The conclusion changes in the thin-layer model. Using the constant intrinsic
ground state as a trial function one finds
\begin{equation}
 E_{10}^{\rm TL}\leq
 -C\,\frac{\pi\chi^2}{2\eta{\cal A}}
 \ln\!\left(\frac{a}{b}\right)<0.
\label{eq:closedvariational}
\end{equation}
In the cylinder limit $\eta\to0$, $\eta^{-1}\ln(a/b)\to h/a$,
so that the bound becomes $-C\pi h/(2a{\cal A})$. Thus every capped
surface in this family with $h>0$ has a ground state below the intrinsic
zero mode. We call it curvature-bound, although on a compact surface every
state is normalizable.
Moreover, $\mathcal A$ remains finite as $b\to0$, while the right-hand side of
Eq. \eqref{eq:closedvariational} tends to $-\infty$. The ideal thin-layer
ground energy is consequently unbounded below even though the surface has no
boundary.

The actual collapse is stronger than the logarithmic variational bound.
Introducing the dimensionless radius $y=r/b$ on the cone and scaling all small-cap lengths by $b$ reduces the localized
problem to a dimensionless, $H$-dependent half-line eigenvalue equation. The squared line element $dl^2$, surface area element $dA$, and scalar
Laplace-Beltrami operator $\Delta_\Sigma$ on the wall $\Sigma$ follow as
\begin{equation}
 \frac{E_{10}^{\rm TL}}{E_a}
 \sim-\frac{{\cal C}(H)}{(b/a)^2},\qquad b/a\to0.
\label{eq:closedasymptotic}
\end{equation}
Here $\mathcal C(H)$ is the positive dimensionless binding coefficient of the rescaled ground state. To determine it, let
\begin{equation}
 \eta_0=\frac{1}{\sqrt{1+H^2}},
\end{equation}
\begin{equation}
 \chi_0=\frac{H}{\sqrt{1+H^2}},
\end{equation}
\begin{equation}
 \zeta=\frac{\chi_0}{2\eta_0}=\frac{H}{2},
\end{equation}
and
\begin{equation}
 \gamma_*(\gamma_*+1)=-{\cal C}/\chi_0^2.
\end{equation}
Matching the pole-regular
small-cap solution to the decaying conical solution yields
\begin{equation}
 \chi_0\left.
 \frac{\partial}{\partial\theta}
 \ln P_{\gamma_*}(\cos\theta)\right|_{\theta=\arccos\eta_0}
 =
 \sqrt{\cal C}\,
 \frac{K_{i\zeta}'(\sqrt{\cal C}/\eta_0)}
 {K_{i\zeta}(\sqrt{\cal C}/\eta_0)} .
\label{eq:Cclosed}
\end{equation}
For each fixed height ratio $H=h/a$, Eq. \eqref{eq:Cclosed} gives the
bound states of the limiting problem near the small cap. A positive
root $c$ corresponds to a scaled energy $b^2E/C=-c$, where
$C=\hbar^2/(2m_e)$. The largest root therefore gives the lowest energy
and defines the ground-state coefficient $\mathcal C(H)$. The smaller
roots correspond to excited states. Their scaled energies approach zero
from below, and the ratio of successive binding energies approaches a
constant near this threshold.

For $H=1$, the largest root is $\mathcal C(1)=1.40817\times10^{-3}$.
At $b/a=0.05$, the leading small-$b$ formula
\eqref{eq:closedasymptotic} predicts $E_{10}^{\rm TL}/E_a\simeq-0.563$,
while the calculation on the full capped surface gives $-0.770$
(Table \ref{tab:closed}). The limiting calculation treats the cone
beyond the small cap as extending indefinitely. At this radius ratio,
however, the wavefunction still has appreciable amplitude where the
cone meets the large cap. The large cap therefore influences the energy.

The boundary condition at the narrow end explains why the open and
capped frusta have different ground-state coefficients. On the open
frustum the wavefunction vanishes at $r=b$. On the capped frustum it
extends across that circle and remains regular at the small-cap pole.
In both geometries the ground state becomes localized near the narrow
end as $b\to0$. More precisely, for any fixed $0<r_0<a$, the
probability on the conical segment $b\leq r<r_0$, together with the
probability on the small cap when present, tends to one.

To calculate the energy levels of the closed surface, we write the radial
equation in integral form. Let $\sigma$ be the arc length along a meridian,
measured from one pole to the other, and let $\rho(\sigma)$ be the distance
from the symmetry axis. We multiply the radial equation by
$\rho(\sigma)v(\sigma)$ and integrate over the full meridian of length $L$.
Here $v$ is any real test function satisfying the same pole conditions as
the radial wave function $R$: it is regular for $m=0$ and vanishes at both
poles for $m\ne0$, where $m$ is the azimuthal quantum number.

Integration by parts transfers one derivative from $R$ to $v$. The pole
conditions make the boundary terms vanish, and the contributions from
the two sides of each cap junction cancel because $\rho R'$ is continuous
there. The resulting equation, called the weak form, must hold for every
such $v$:
\begin{equation}
\begin{aligned}
 &\int_0^L \rho R'v'\,d\sigma
 + \int_0^L \left(\frac{m^2}{\rho}
                 + \frac{\rho V_g}{C}\right)Rv\,d\sigma \\
 &\qquad = \lambda \int_0^L \rho Rv\,d\sigma .
\end{aligned}
\label{eq:closedweak}
\end{equation}
Primes denote derivatives with respect to $\sigma$, and
$\lambda=E/C$ is the energy eigenvalue $E$ divided by
$C=\hbar^2/(2m_e)$. Here $V_g$ is the geometric potential in the
thin-layer model. Setting $V_g=0$ gives the intrinsic model.
When $a=b$, the central segment is a cylinder of radius $a$ capped
by two hemispheres. As $h\to0$, the cylinder shrinks away and the
two caps form a sphere. The geometric potential vanishes on the sphere
because its principal curvatures are equal. Both Hamiltonians therefore
give $E_l/E_a=l(l+1)$, where $l=0,1,2,\ldots$ is the orbital angular
momentum quantum number. For each $l$, all states with $m=-l,\ldots,l$
have the same energy.

The capped frustum retains rotational symmetry about its axis, but
its shape lifts part of this spherical degeneracy. For example,
Table \ref{tab:closed} shows that at $h=a$ and $b/a=0.5$, the first
excited intrinsic state in the $m=0$ sector lies below the lowest
states with $m=\pm1$. On the sphere, all three belong to the same
$l=1$ level.

\begin{figure*}[tbp]
\centering
\includegraphics[width=.96\textwidth]{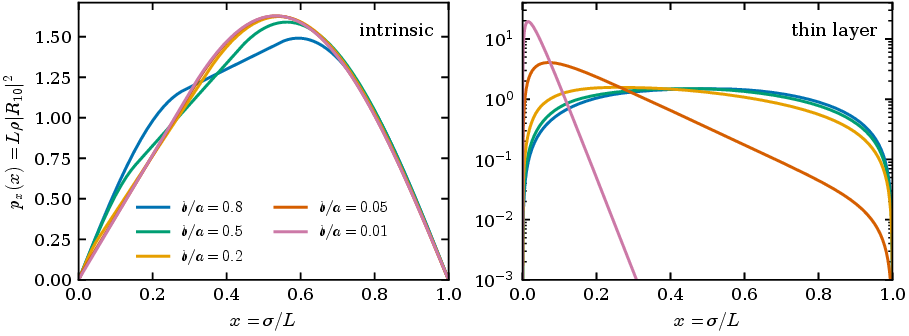}
\caption{Normalized ground-state marginal density
$p_x(x)=L\rho(\sigma)|R_{10}(\sigma)|^2$, $x=\sigma/L$, on the tangent-continuously capped surface for
$h/a=1$; the thin-layer panel uses a logarithmic scale. The intrinsic ground state is constant per unit area; the changing
curves reflect only the surface circumference. The thin-layer state becomes
genuinely localized near the shrinking small cap and adjacent conical region.}
\label{fig:closeddensity}
\end{figure*}

The ground state reveals a further distinction between the two
Hamiltonians. In the intrinsic model, the ground-state wavefunction
is constant over the closed surface, so its energy is zero and its
probability density per unit area is uniform for every radius ratio.
In the thin-layer model, the attractive geometric potential on the
conical segment is strongest near the smaller rim. As $b/a$ decreases,
the ground-state energy becomes more negative over the range shown in
the table, and the probability becomes increasingly concentrated near
the small cap and the adjoining conical region, as illustrated in
Fig. \ref{fig:closeddensity}.\begin{table*}[t]
\centering
\caption{Dimensionless energies $\ee_{jm}=E_{jm}/E_a$ for the
spherically capped frustum with $h/a=1$. For each angular quantum
number $m$, the index $j=1,2,\ldots$ labels the meridional states
in order of increasing energy.}
\label{tab:closed}
\renewcommand{\arraystretch}{1.12}
\begin{tabular}{crrrrrr}
\toprule
& \multicolumn{3}{c}{Intrinsic Hamiltonian}
& \multicolumn{3}{c}{Thin-layer Hamiltonian} \\
\cmidrule(lr){2-4}\cmidrule(lr){5-7}
$\beta=b/a$ & $\ee_{10}$ & $\ee_{20}$ & $\ee_{11}$
            & $\ee_{10}$ & $\ee_{20}$ & $\ee_{11}$ \\
\midrule
0.05 & 0 & 0.950959 & 1.046530 & $-0.770283$ & 0.313463 & 1.028431 \\
0.20 & 0 & 1.047951 & 1.209441 & $-0.179272$ & 0.724439 & 1.179500 \\
0.50 & 0 & 1.169791 & 1.551188 & $-0.126171$ & 1.016033 & 1.476117 \\
0.80 & 0 & 1.132484 & 1.707071 & $-0.106184$ & 1.094009 & 1.575708 \\
\bottomrule
\end{tabular}
\end{table*}

\section{Magnetic response of the capped surface}
\label{sec:magnetic}

We now place the tangent-continuously closed surface in a spatially uniform
field $\boldsymbol B=B\hat{\boldsymbol z}$, where $B$ is its signed axial component and $\hat{\boldsymbol z}$ is the unit vector along the symmetry axis.  The
electron has charge $-e$, where $e>0$.  We determine where the lowest orbital levels cross and follow the probability near the narrow end through these crossings. We then include the energy of the electron spin in the field.

Let $\boldsymbol A$ denote the magnetic vector potential and $\hat{\boldsymbol\phi}$ the unit vector tangent to circles of fixed $\sigma$. In the symmetric gauge,
\begin{equation}
 \boldsymbol A=\frac{B}{2}(-y,x,0)
 =\frac{B\rho}{2}\,\hat{\boldsymbol\phi}.
 \label{eq:symmetricgauge}
\end{equation}
Its pullback to the surface has covariant components
\begin{equation}
 A_\sigma=0,
\end{equation}
and
\begin{equation}
 A_\phi=\boldsymbol A\mathbin{\cdot}
 \frac{\partial\boldsymbol X}{\partial\phi}=\frac{B\rho^2}{2}.
 \label{eq:gaugepullback}
\end{equation}
Although the coordinate $\phi$ degenerates at the two poles,
$A_\phi=O(\rho^2)$ there, so this gauge is regular on the entire closed
surface.  The normal component is locally
$B_n=\boldsymbol B\cdot\hat{\boldsymbol n}=B\rho'(\sigma)$ for the
outward normal, with $\sigma$ increasing from the small-cap pole at the top
of the surface (see Fig. \ref{fig:closedgeometry}).  It changes sign between the two sides, and the total
flux through the closed surface vanishes, as required by Gauss's law for
magnetism.  Consequently, no monopole patching or flux quantization condition
is involved.

With minimal coupling, the orbital Hamiltonian is given by
\begin{equation}
 \begin{aligned}
 \widehat H_B^{\rm orb}={}&
 -C\frac{1}{\rho}\frac{\partial}{\partial\sigma}
 \left(\rho\frac{\partial}{\partial\sigma}\right)\\
 &+\frac{1}{2m_e\rho^2}
 \left(-i\hbar\frac{\partial}{\partial\phi}
       +\frac{eB\rho^2}{2}\right)^2+V_g .
 \end{aligned}
 \label{eq:magHamiltonian}
\end{equation}
in which $C=\hbar^2/(2m_e)$ and $V_g$ is zero in the intrinsic model and is the
da Costa potential in the thin-layer model. In the thin-layer case, this
form follows from the formalism of Ferrari and Cuoghi
\cite{FerrariCuoghi2008}. Here the symmetric-gauge
potential is tangent to the surface ($A_n=0$). For finite thickness we
assume that the magnetic length
$\ell_B=(\hbar/e|B|)^{1/2}\simeq25.7 {\rm nm}/\sqrt{|B[{\rm T}]|}$ remains large
compared with the confinement thickness. At the fields of
Table \ref{tab:magcrossings} (11-35 T), $\ell_B\simeq4$-$8$ nm.  Since the magnetic field is parallel to the symmetry axis, the
Hamiltonian preserves axial symmetry, and $m$ remains a good quantum
number.  Thus
$\Psi_{jm}=R_{jm}(\sigma)e^{im\phi}/\sqrt{2\pi}$, $m\in\mathbb Z$, and the
radial equation is
\begin{equation}
 -\frac{1}{\rho}\frac{d}{d\sigma}
 \left(\rho\frac{dR}{d\sigma}\right)
 +\left[\frac{(m+\kappa_B\rho^2)^2}{\rho^2}
 +\frac{V_g}{C}\right]R=\lambda R,
 \label{eq:magradial}
\end{equation}
in which $\kappa_B=eB/(2\hbar)$ and $\lambda=E/C$.
The axial magnetic field is regular at both poles, so the same pole
conditions apply as at zero field. As the distance $\rho$ from the
symmetry axis tends to zero, the radial amplitude $R$ remains finite
for $m=0$. For $m\ne0$, the regular solution vanishes as
$\rho^{|m|}$. This ensures that the wavefunction has a unique value
at the pole, where all azimuthal angles $\phi$ correspond to the
same point. Since $A_\sigma=0$ and $A_\phi$ is continuous, $R$ and
$dR/d\sigma$ remain continuous at both cap-cone joins.

It is useful to expand the square in Eq. \eqref{eq:magradial}.  With the
positive cyclotron frequency $\omega_c=eB/m_e$ for $B>0$, we write
\begin{equation}
 \widehat H_m^{\rm orb}(B)=\widehat H_{|m|}^{\rm orb}(0)
 +\frac{m}{2}\hbar\omega_c
 +\frac{m_e\omega_c^2}{8}\rho^2.
 \label{eq:magdecomposition}
\end{equation}
The middle term is the orbital Zeeman shift and the last is diamagnetic.
Equation \eqref{eq:magdecomposition} gives the exact relations
\begin{align}
 E_{j,m}^{\rm orb}(B)-E_{j,-m}^{\rm orb}(B)&=m\hbar\omega_c,
 \label{eq:exactsplit}
\end{align}
and
\begin{align}
 E_{j,m}^{\rm orb}(B)&=E_{j,-m}^{\rm orb}(-B).
 \label{eq:timesymmetry}
\end{align}
Thus the zero-field $\pm m$ degeneracy is lifted linearly, whereas an $m=0$
level has no linear orbital shift.  The radial functions of the $+m$ and
$-m$ partners at the same $|B|$ are identical because their operators differ
only by the constant in Eq. \eqref{eq:magdecomposition}.

We measure the strength of the axial magnetic field by the flux it
produces through the circular disk bounded by the larger rim of the
frustum. This disk has radius $a$ and is perpendicular to the field,
so the flux through it is $\Phi_a=\pi a^2 B$. Dividing this flux by
the single-electron flux quantum, $\Phi_0=2\pi\hbar/e$, gives the
dimensionless field parameter
\begin{equation}
 \zeta_B=\frac{\Phi_a}{\Phi_0}
        =\frac{eBa^2}{2\hbar}
        =\kappa_B a^2 .
 \label{eq:dimensionlessfield}
\end{equation}
Thus $\zeta_B=1$ corresponds to one flux quantum through this disk.
It is the magnetic flux through the reference disk of radius $a$ in units of
the single-electron flux quantum.  For $a=10 \mathrm{nm}$,
$\zeta_B=0.0759634 B[\mathrm T]$, while
$\hbar\omega_c/E_a=4\zeta_B$.

The magnetic problem remains separable, although the special functions differ
from those at $B=0$.  On a spherical cap of radius ${\cal R}_i$, let $\theta$
be its polar angle measured from the corresponding pole and define
$c_i=\kappa_B{\cal R}_i^2$.  The pole-regular cap function
${\cal S}_i(\theta;\lambda,\kappa_B)$ solves
\begin{equation}
 \frac{1}{\sin\theta}\frac{d}{d\theta}
 \left(\sin\theta\frac{d{\cal S}_i}{d\theta}\right)
 +\left[\Lambda_i+c_i^2\cos^2\theta
 -\frac{m^2}{\sin^2\theta}\right]{\cal S}_i=0,
 \label{eq:magspheroidal}
\end{equation}
where
\begin{equation}
 \Lambda_i=\lambda{\cal R}_i^2-2mc_i-c_i^2.
 \label{eq:magspheroidalparameter}
\end{equation}
This is the oblate angular spheroidal equation. Because
$\Lambda_i$ is generally not a full-sphere eigenvalue, the pole-regular solution is not a
standard spheroidal eigenfunction. It can be obtained from its power series
about the pole or by direct integration of Eq. \eqref{eq:magspheroidal}.  It reduces to the associated
Legendre equation used in Eq. \eqref{eq:capLegendre} when $B=0$.

On the conical segment, we use $r=\rho$ and respectively, the Bessel order $\nu$, magnetic scale $\gamma_B$, and shifted spectral parameter $Q^2$ are given by
\begin{equation}
 \nu^2=\frac{m^2-\delta_{\rm TL}\chi^2/4}{\eta^2},
 \label{eq:magconepars1}
\end{equation}
\begin{equation}
 \gamma_B=\frac{|\kappa_B|}{\eta},
 \label{eq:magconepars2}
\end{equation}
and
\begin{equation}
 Q^2=\frac{\lambda-2m\kappa_B}{\eta^2},
 \label{eq:magconepars}
\end{equation}
where $\delta_{\rm TL}=0$ intrinsically and $1$ in the thin-layer model.  The
radial equation therefore becomes
\begin{equation}
 \frac{d^2R}{dr^2}+\frac{1}{r}\frac{dR}{dr}
 +\left(Q^2-\gamma_B^2r^2-\frac{\nu^2}{r^2}\right)R=0.
 \label{eq:magconeeq}
\end{equation}
For $B\ne0$, a convenient pair of solutions at generic energies is
\begin{align}
 F(r)&=\xi^{\nu/2}e^{-\xi/2}M(a_K,1+\nu,\xi),\nonumber\\
 G(r)&=\xi^{\nu/2}e^{-\xi/2}U(a_K,1+\nu,\xi),
 \label{eq:kummersolutions}
\end{align}
where
\begin{align}
 \xi&=\gamma_B r^2,\qquad
 a_K=\frac{1+\nu}{2}-\frac{Q^2}{4\gamma_B},\nonumber
\end{align}
with $M$ and $U$ the Kummer and Tricomi confluent hypergeometric functions.
Explicitly, with $\xi=\gamma_B r^2$ and
$R=\xi^{\nu/2}e^{-\xi/2}w(\xi)$, Eq. \eqref{eq:magconeeq} becomes Kummer's
equation
\begin{equation}
 \xi\frac{d^2w}{d\xi^2}+(1+\nu-\xi)\frac{dw}{d\xi}-a_Kw=0 .
 \label{eq:kummerform}
\end{equation}
The constant term $2m\kappa_B$ produced by expanding
$(m+\kappa_B r^2)^2/r^2$ has been absorbed into $Q^2$ in
Eq. \eqref{eq:magconepars}, and the $\kappa_B^2r^2$ term becomes the
$-\gamma_B^2r^2$ term of Eq. \eqref{eq:magconeeq}.
For $a_K=0,-1,-2,\ldots$, the functions $M$ and $U$ are proportional.
To define the secular equation at all energies, we use the real fundamental
pair $f,g$ of Eq. \eqref{eq:magconeeq} with $f(b)=1$, $f'(b)=0$, $g(b)=0$, and $g'(b)=1/b$.

Furthermore, Abel's identity gives $fg'-f'g=1/r$ throughout the conical segment.
Where the pair in Eq. \eqref{eq:kummersolutions} is independent, a linear
change of basis gives the same $f,g$. Direct initial-value integration
also covers imaginary $\nu$ and the exceptional Kummer parameters.
At zero field, the Bessel formulation above is convenient.

Similar to the zero-magnetic-field case, let us introduce
\begin{align}
 S_b&={\cal S}_b(\theta_0),&
 \widetilde D_b&={\cal R}_b^{-1}{\cal S}_b'(\theta_0),
\end{align}
and
\begin{align}
 S_a&={\cal S}_a(\pi-\theta_0),&
 \widetilde D_a&={\cal R}_a^{-1}{\cal S}_a'(\pi-\theta_0),
\end{align}
and write $f_i=f(i)$ and $g_i=g(i)$ for $i=a,b$. Here primes on
$f,g$ denote derivatives with respect to $r$.
  The exact orbital spectrum is then given by
\begin{equation}
 \det {\mathsf M}_m(E,B)=0,
 \label{eq:magquant}
\end{equation}
with
\begin{equation}
 {\mathsf M}_m(E,B)=
 \begin{pmatrix}
 S_b&-f_b&-g_b&0\\
 \widetilde D_b&-\eta f_b'&-\eta g_b'&0\\
 0&f_a&g_a&-S_a\\
 0&\eta f_a'&\eta g_a'&\widetilde D_a
 \end{pmatrix}.
 \label{eq:magmatchingmatrix}
\end{equation}
Equations \eqref{eq:magspheroidal}-\eqref{eq:magmatchingmatrix} are an exact
semi-analytic specification of every eigenvalue and eigenfunction for given
$a$, $b$, $h$, $B$, $m$, and choice of surface Hamiltonian.  They also give a
direct route for high-precision root finding.

To treat positive and negative energies in the same equation, we
measure lengths in units of the larger rim radius $a$ and energies
in units of $E_a=\hbar^2/(2m_ea^2)$. Thus $x=\sigma/a$ is the
dimensionless arclength along the meridian, $r(x)=\rho(ax)/a$ is the
dimensionless distance from the symmetry axis, and
$\overline V_g(x)=V_g(ax)/E_a$ is the dimensionless geometric potential.

For a fixed angular quantum number $m$, let $R(x)$ denote the
meridional wavefunction and $\varepsilon=E/E_a$ its dimensionless
energy. Multiplying the radial equation by $r(x)v(x)$, where $v(x)$
is a real test function satisfying the same pole conditions as $R$,
and integrating by parts gives
\begin{equation}
\begin{aligned}
&\int_0^{L/a}\!\left[
  r\,\frac{dR}{dx}\frac{dv}{dx}
  + \left(\frac{(m+\zeta_B r^2)^2}{r}
          + r\,\overline V_g\right)Rv
  \right]dx \\
&\qquad = \varepsilon \int_0^{L/a} rRv\,dx .
\end{aligned}
\label{eq:magweak}
\end{equation}
At zero field, the levels in Table \ref{tab:closed} are degenerate
under $m\to -m$, and the orbital ground state has $m=0$ in both models.
A positive axial field lifts the degeneracy. For each $m>0$, the state
with angular quantum number $-m$ lies below its $+m$ partner by
$m\hbar\omega_c$, as given by Eq. \eqref{eq:exactsplit}.

\begin{figure*}[tbp]
\centering
\includegraphics[width=.94\textwidth]{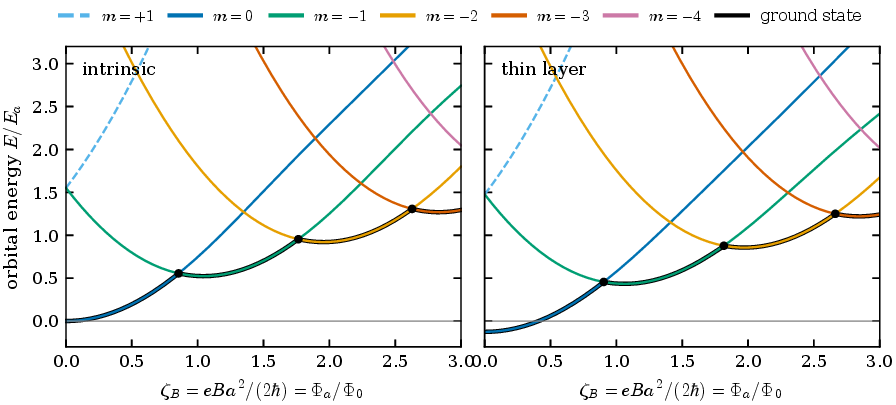}
\caption{Lowest radial orbital branches of the closed surface versus the
dimensionless axial field for $b/a=0.5$ and $h/a=1$.  The colored curves have
the indicated $m$; the dashed light-blue curve is the $m=+1$ partner.
Dots mark the ground-state transitions of Table \ref{tab:magcrossings}.
The thick black curve is the minimum over all displayed sectors and therefore
the orbital ground-state envelope.  The intrinsic result starts from the
constant zero-energy state, whereas the thin-layer result starts from the
curvature-bound state.}
\label{fig:magspectrum}
\end{figure*}

For $b/a=0.5$ and $h=a$, the $m=-1$ level eventually falls below the
$m=0$ level and becomes the orbital ground state. This first crossing
occurs at $\zeta_B\simeq0.855$ in the intrinsic model and at
$\zeta_B\simeq0.903$ in the thin-layer model. In both cases, the ground
state subsequently passes through the $m=-2$ and $m=-3$ sectors over
the field range shown in Fig. \ref{fig:magspectrum}.
This figure shows the lowest meridional branch ($j=1$) in
several angular sectors for $b/a=0.5$ and $h/a=1$.  The $m=0$ branch rises quadratically at weak field. More generally,
the Hellmann-Feynman relation gives
$d\varepsilon_{j0}/d(\zeta_B^2)=\langle(\rho/a)^2\rangle_{j0}$,
whose value changes with the radial state.  Negative-$m$ branches initially move down
because of the orbital Zeeman term and then turn upward as the diamagnetic
confinement grows.  Their successive intersections form the true ground-state
envelope.  The first three transitions are quantified in
Table \ref{tab:magcrossings}. We verified that the second meridional
branch ($j=2$) of every displayed sector, and the sectors $m=-4$, $-5$, and
$+1$, lie above this envelope over the whole interval $0\le\zeta_B\le3$.
For $n\geq4$ the angular potential for $m=-(n+1)$ exceeds that for
$m=-n$ pointwise in Fig. \ref{fig:magspectrum}, since their dimensionless
difference is $(2n+1)/r^2-2\zeta_B>0$ for $r^2\leq1.25$ and
$\zeta_B\leq3$. This also excludes higher $|m|$ from that envelope.
Because $\zeta_B$ depends only on the flux through the reference disk, the
crossing fields are independent of the effective mass, whereas all energies
scale as $m_e/m^*$. For $a=50$ nm the first transition already occurs at
$B_c\simeq0.45$ T (intrinsic) and $0.48$ T (thin layer).  For the thin-layer model the negative
zero-field energy crosses zero at $\zeta_B=0.410314$ ($B=5.401 \mathrm T$ for
$a=10 \mathrm{nm}$). Since the surface is compact, this is a crossing of the fixed
energy reference on a surface with a discrete spectrum.

\begin{table*}[t]
\centering
\caption{First three orbital ground-state crossings for the capped
frustum with $b/a=0.5$ and $h/a=1$. Each arrow gives the change in
the azimuthal quantum number $m$ as the axial field increases.
At each crossing, $\zeta_{B,c}$ is the dimensionless field and
$\varepsilon_c=E_c/E_a$ is the common energy of the two states in
units of $E_a$. The field $B_c$ is given in tesla for $a=10$ nm.
At fixed $b/a$ and $h/a$, it scales as $B_c\propto a^{-2}$.}
\label{tab:magcrossings}
\renewcommand{\arraystretch}{1.12}
\begin{tabular}{crrrrrr}
\toprule
& \multicolumn{3}{c}{Intrinsic Hamiltonian}
& \multicolumn{3}{c}{Thin-layer Hamiltonian} \\
\cmidrule(lr){2-4}\cmidrule(lr){5-7}
Transition & $\zeta_{B,c}$ & $\varepsilon_c$ & $B_c$ (T)
           & $\zeta_{B,c}$ & $\varepsilon_c$ & $B_c$ (T) \\
\midrule
$ 0 \to -1$ & 0.855010 & 0.555426 & 11.256 & 0.903471 & 0.455512 & 11.894 \\
$-1 \to -2$ & 1.764925 & 0.953831 & 23.234 & 1.816324 & 0.877643 & 23.911 \\
$-2 \to -3$ & 2.628641 & 1.306908 & 34.604 & 2.662641 & 1.249813 & 35.052 \\
\bottomrule
\end{tabular}
\end{table*}

The height affects the crossings through the meridional profile and the cap
radii, even at fixed $b/a$ and $\zeta_B$.  For example, at $b/a=0.5$ the
intrinsic first crossing occurs at $\zeta_B=0.5443$, $0.8550$, and $0.9400$
for $h/a=0.5$, $1$, and $2$, respectively. The corresponding thin-layer
values are $0.5610$, $0.9035$, and $1.0395$.  Thus, a taller capped frustum
delays the first angular-momentum change in this example.

\begin{figure}[tbp]
\centering
\includegraphics[width=.5\textwidth]{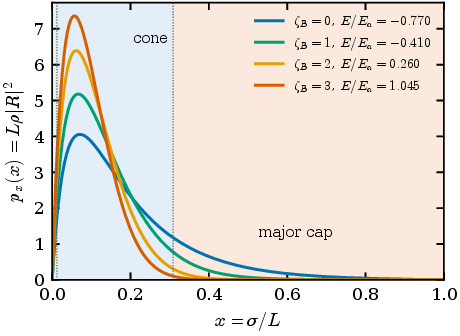}
\caption{Thin-layer $m=0$ marginal densities for $b/a=0.05$ and $h/a=1$.
The pale green, blue, and orange backgrounds mark the small cap
($x<0.012$), conical segment, and major cap, respectively; dotted lines
mark the joins.  Increasing
the field suppresses the probability at large cylindrical radius and
concentrates it near the small-radius end.  The legend gives the corresponding
dimensionless orbital energies.}
\label{fig:magdensity}
\end{figure}

The diamagnetic potential is proportional to $\rho^2$ and therefore penalizes
the large-radius part of the surface.  Figure \ref{fig:magdensity} isolates
this spatial effect for the thin-layer state at $b/a=0.05$.  The $m=0$ state
remains the orbital ground state over the plotted interval.  As $\zeta_B$
increases from $0$ to $3$, the probability in the  region $\sigma/L<0.2$ rises from $0.639$ to $0.938$, while
$\langle(\rho/a)^2\rangle$ falls from $0.470$ to $0.138$.  At the same time
the energy rises from $-0.7703E_a$ to $1.0446E_a$.  Magnetic compression
toward the symmetry axis therefore strengthens small-radius localization but
does not make the curvature-bound energy more negative.

The direction of redistribution changes when the ground state switches
angular sectors. Table \ref{tab:magprob} compares the two geometries in
Figs. \ref{fig:magspectrum} and \ref{fig:magdensity}. At $b/a=0.5$
the three crossings move the ground state into the $m=-3$ sector by
$\zeta_B=3$. The probability in the first fifth of the meridian then
falls below $0.2\%$, while the mean squared cylindrical radius increases.
For $m<0$ and $B>0$, the angular potential
$(m+\kappa_B\rho^2)^2/\rho^2$ attains its minimum at
$\rho^2=|m|/\kappa_B$ when this radius is accessible. For $m=0$ the
magnetic potential instead favors small cylindrical radius at either pole.
In the sharper geometry the conical curvature attraction already selects
the neighborhood of the small cap at zero field.

\begin{table}[tb]
\centering
\caption{Thin-layer orbital ground state at $h=a$.
$P_{0.2}$ is the probability integrated over $0\leq\sigma/L<0.2$.
The two radii correspond to Figs. \ref{fig:magspectrum} and
\ref{fig:magdensity}.}
\label{tab:magprob}
\begin{tabular}{ccrrr}
\toprule
$b/a$ & $\zeta_B$ & $m$ & $P_{0.2}$ & $\langle(\rho/a)^2\rangle$\\
\midrule
0.05 & 0 &  0 & 0.63891 & 0.46986\\
0.05 & 3 &  0 & 0.93793 & 0.13754\\
0.50 & 0 &  0 & 0.13613 & 0.75838\\
0.50 & 3 & $-3$ & 0.00136 & 1.04696\\
\bottomrule
\end{tabular}
\end{table}

For fixed finite $B$, the sharp-tip limit is not qualitatively altered.  In
the intrinsic theory, the wavefunction remains regular, and the probability
on the shrinking cap still vanishes with its area.  In the thin-layer theory,
the localized scale is $\rho=O(b)$, on which the diamagnetic energy is
$O(B^2b^2)$, whereas the curvature energy is $O(-1/b^2)$.  Hence
Eq. \eqref{eq:closedasymptotic} remains the leading asymptotic behavior. Accordingly,
the ground-state probability approaches unity in every fixed neighborhood of
the small cap and adjacent conical tip, and no fixed uniform field prevents
the ideal thin-layer collapse.  A field that scaled as $B=O(b^{-2})$ would
compete with this limit, but that is a different, jointly singular scaling.

If spin is retained but spin-orbit coupling is neglected, the standard Pauli
term simply adds
\begin{equation}
 E_{jms}(B)=E_{jm}^{\rm orb}(B)+g_s\mu_BBs,
 \qquad s=\pm\frac12,
 \label{eq:paulizeeman}
\end{equation}
where $s$ is the spin projection along the field in units of $\hbar$, $g_s$ is the electron spin factor with $g_s\simeq2.002319$ for a free electron and
$\mu_B=e\hbar/(2m_e)$ is the Bohr magneton.  For $g_s=2$ the two shifts are
$\pm\hbar\omega_c/2$.  Thus every orbital curve in
Fig. \ref{fig:magspectrum} produces two spin branches with opposite linear Zeeman shifts.  In a
solid, both $m_e$ in the orbital term and the effective $g$ factor must be
replaced by their material values. For GaAs-like parameters,
$m^*=0.067m_e$ and $g^*\simeq-0.44$, the spin splitting
$|g^*|\mu_BB$ is only $|g^*|m^*/(2m_e)\simeq1.5\%$ of the orbital
quantum $\hbar eB/m^*$, and the uniform Zeeman shift cancels exactly between levels on the same
spin branch. The orbital ground-state crossing fields therefore remain
unchanged in this model.  Curvature-induced spin connections and
spin-orbit interactions are not part of the scalar surface model considered
here.

\section{Discussion and conclusions}

We studied how the shape of a truncated cone, the presence of rims, and
an axial magnetic field affect the energy and spatial distribution of
an electron confined to its surface. We considered a frustum of height
$h$, with smaller rim radius $b$ and larger rim radius $a$. In the open
geometry, the wave function vanishes at both rims. In the closed
geometry, spherical caps meet the frustum tangentially at the same
radii, allowing the electron to move across each join. For both surfaces,
we compared two descriptions of confinement. The intrinsic Hamiltonian
describes motion determined by the surface metric. The thin-layer
Hamiltonian also includes the geometric potential that arises when the
electron is confined in the direction normal to the surface.

Closing the rims reveals the clearest distinction between the two
descriptions. On the open frustum, the hard walls give a discrete
spectrum in both models. As the inner rim shrinks, the thin-layer
ground-state energy falls below zero once the radius ratio crosses a
height-dependent threshold. On the closed surface, the intrinsic
ground state has exactly zero energy and uniform probability per unit
area for every radius ratio. The thin-layer ground state, by contrast,
has negative energy for every $h>0$. The origin of this difference can
be identified geometrically. The two principal curvatures are equal
on each spherical cap, so the geometric potential vanishes there. On
the conical part, the potential is attractive and grows stronger
toward the narrow end. The concentration of probability near the small
cap therefore originates in the adjacent conical region and persists
even after the hard-wall rim is removed.

The distinction becomes sharper as $b$ tends to zero at fixed $a$ and
$h$. The intrinsic ground state remains regular in both geometries. For
the open cone, the shrinking inner rim leaves a slowly decaying,
logarithmic correction to the limiting axisymmetric energy. In the
thin-layer model, the axisymmetric electron experiences an attractive
inverse-square potential strong enough to cause collapse. As the rim
shrinks, the probability in any fixed neighborhood of the tip tends to
one, and the ground-state energy decreases in proportion to $-1/b^2$.
Replacing the inner hard wall with a spherical cap changes the
coefficient of this energy law. At the ideal sharp apex itself, the
energy is unbounded below, and there is no normalizable ground state.
The prediction for a physical sample is thus a strong sensitivity of
the binding energy and localization length to the structure of the tip.
A fixed finite axial field does not remove this sensitivity, since its
orbital contribution becomes subleading on the shrinking localization
scale.

The magnetic response of the capped surface shows why increasing the
field can move probability in either direction. An axial field
preserves the azimuthal quantum number $m$, and splits states with
opposite nonzero values of $m$. For $h=a$ and $b/a=0.5$, both models
exhibit the ground-state sequence $m=0,-1,-2,-3$ as the dimensionless
field $\zeta_B$ increases from zero to three. Each crossing favors a
state with a higher centrifugal cost near the axis, and probability
shifts toward larger cylindrical radii. For the more strongly tapered
surface with $b/a=0.05$, the thin-layer ground state remains in the
$m=0$ sector throughout the same field interval. In this sector the
magnetic contribution increases with the square of the cylindrical
radius, so the field reinforces localization near the narrow end.
Whether the field draws probability toward the tip or away from it
therefore depends on whether the ground state changes its angular
momentum.

These results suggest that tapered semiconductor shells could provide
a setting for probing curvature-induced confinement. Spectroscopy could
locate the fields at which the orbital ground state changes, while a
spatially resolved measurement of the lowest state could reveal whether
the electron moves toward or away from the tip. The crossing fields
scale as $a^{-2}$ for geometrically similar samples, providing a direct
test across different sizes. The main open problem is to determine how
tip rounding and a finite confinement width set the binding energy and
localization length in a real shell. For an open sample, the predicted
negative-energy regime requires an inner radius small enough to cross
the binding threshold while the local radius of curvature remains large
compared with the confinement width. Taller frusta allow both conditions
to hold over a wider range of inner radii. Further work should establish
how realistic rim confinement shifts this range and how material
properties, particularly the band effective mass and spin-orbit
coupling, affect the observable magnetic spectrum.

\end{document}